\documentclass[twocolumn,journal]{IEEEtran}

\usepackage{amsfonts}
\usepackage{amsmath}
\usepackage{amsthm}
\usepackage{amssymb}
\usepackage{graphicx}
\usepackage[T1]{fontenc}
\usepackage{supertabular}
\usepackage{longtable}
\usepackage[usenames,dvipsnames]{color}
\usepackage{bbm}
\usepackage{fancyhdr}
\usepackage{breqn}
\usepackage{fixltx2e}
\usepackage{capt-of}
\usepackage{tikz}
\usetikzlibrary{matrix}
\usepackage{endnotes}
\usepackage{soul}
\usepackage{marginnote}

\newcommand{\mathsym}[1]{}
\newcommand{\unicode}[1]{}

\usepackage{hyperref}

\usepackage{graphicx}
\graphicspath{{figures/}{/Users/nntaleb/Dropbox/Latex/SilentRisk/}}
 
\usepackage[framemethod=TikZ]{mdframed}
\usepackage[framemethod=TikZ]{mdframed}
\usepackage{framed}

\usepackage{enumitem}

\graphicspath{{figures/}{/Users/nntaleb/Dropbox/Latex/Collectednew/}}
\mdfsetup{%
nobreak=false,
   middlelinecolor=black,
   middlelinewidth=1pt,
   backgroundcolor=yellow!20,
   roundcorner=3pt}

\mdtheorem[nobreak=true,outerlinewidth=1,
backgroundcolor=yellow!50, outerlinecolor=black,innertopmargin=0pt,splittopskip=\topskip,skipbelow=\baselineskip, skipabove=\baselineskip,ntheorem,roundcorner=5pt,font=\itshape]{theorem}{Theorem}

\mdtheorem[nobreak=true,outerlinewidth=1,
backgroundcolor=yellow!20, outerlinecolor=black,innertopmargin=0pt,splittopskip=\topskip,skipbelow=\baselineskip, skipabove=\baselineskip,ntheorem,roundcorner=5pt,font=\itshape]{remark}{Comment}

\mdtheorem[nobreak=true,outerlinewidth=1,
backgroundcolor=pink!30, outerlinecolor=black,innertopmargin=0pt,splittopskip=\topskip,skipbelow=\baselineskip, skipabove=\baselineskip,ntheorem,roundcorner=5pt,font=\itshape]{proposition}{Proposition}

\mdtheorem[nobreak=true,outerlinewidth=1,
backgroundcolor=yellow!50, outerlinecolor=black,innertopmargin=5pt,splittopskip=\topskip,skipbelow=\baselineskip, skipabove=\baselineskip,ntheorem,roundcorner=5pt,font=\itshape]{background}{Background}

\mdtheorem[nobreak=true,outerlinewidth=1,
backgroundcolor=yellow!50, outerlinecolor=black,innertopmargin=0pt,splittopskip=\topskip,skipbelow=\baselineskip, skipabove=\baselineskip,ntheorem,roundcorner=5pt,font=\itshape]{defiition}{Definition}

\usepackage{hyperref}
\author{Nassim Nicholas Taleb}

\title{{\color{Brown}
Maximum Ignorance Probability and Rare Events}}
\author{

    \IEEEauthorblockN{Nassim Nicholas Taleb\IEEEauthorrefmark{1}\IEEEauthorrefmark{2}
    } \\
     \IEEEauthorblockA{\IEEEauthorrefmark{1}American University of Beirut}\\
       \IEEEauthorblockA{\IEEEauthorrefmark{2}Universa Investments}\\
         
   \thanks{\color{Brown}The present paper had a modest beginning as a blog post in 2020. The author thanks Jamil Borgi for bringing up the surgical $m=0$ problem, participants at the Bloomberg BBQ Quant seminar in January 2024, Bruno Dupire, Andrew Gelman, and various social media commentators. AI was used to detect typos, common errors, and problematic sentences, and help with Mathematica code.}
   }

\usepackage{booktabs}   
\usepackage{balance}    
\newcommand{\Beta}{\mathrm{Beta}}
\newcommand{\Prob}{\mathbb{P}}
\newcommand{\half}{\tfrac{1}{2}}
\newcommand{\pminus}{p_m^{-}}
\begin{document}


%

\maketitle

\begin{mdframed}
	\begin{abstract}
	The problem of estimating the probability of an event that has never, or very rarely, been observed is distinct from that of estimating ordinary frequencies --particularly when we have no background information and no basis to constrain the underlying process. For $m$ realizations in $n$ independent Bernoulli trials, we propose an estimator obtained by maximizing the entropy of the binary partition of the sampling distribution as defined by the observed count. The estimator requires no prior information. It represents the smallest nondecreasing estimator that does not underestimate the true probability more than $\frac{1}{2}$ of the time.
	
	We establish its Poisson limit and show that the effect of a fixed Bayesian prior does not vanish as $n$ increases, for a fixed number of observations $m$. We build on Hughes's Bayesian readings of the estimator and identify the conditions under which it carries practical consequences, notably in the estimation of rare events under informational opacity.
	
	The present solution is particularly applicable to the general problem of induction as symbolized by the classical Black Swan problem.

	\end{abstract}
\end{mdframed}
\section{Introduction and Result}
A maximum entropy alternative to Bayesian methods for the estimation of independent Bernoulli sums, particularly in the absence of past realizations of the event of interest, or with very few realizations, and, further, without the burden of any theory establishing base knowledge.

Consider the estimation of the probability of a rare event under complete opacity --a mechanical failure, a bankruptcy event, an adverse medical outcome, or a financial profit (or loss) of a specified size (or severity). With zero in-sample realizations, the empirical estimate is zero. Even with a few realizations, the empirical frequency will remain extremely imprecise in relative terms. Centrally, a large $n$ for observations does not necessarily translate into large amount of information about a rare event --there are so many things missing for us to produce an evaluation. This is the domain of interest here, particularly empirical frequencies below $\approx1\%$. The 1\% cutoff here is illustrative, not a mathematical cutoff: it is the scarcity of realizations that matters. In particular, the usual disappearance of the influence of a Bayesian prior in large samples does not hold in relative terms when the count stays small. We make this distinction explicit in Section~\ref{sec:rare}.

Let $X_1,\ldots,X_n$ be independent Bernoulli random variables with common probability $p$, and let $X=\sum_{i=1}^n X_i\sim\mathcal{B}(n,p)$, with observed count $m=\sum_{i=1}^n x_i$. We are interested in the estimation of $p$.

We propose that the probability that provides the best statistical overview, $p_m$ (by reflecting the maximum ignorance point), is
\begin{equation}\label{eq:pm}
p_m = 1 - I^{-1}_{\frac12}(n-m,\,m+1),
\end{equation}
for $m<n$, with $p_n=1$, and where $I_{\cdot}(\cdot,\cdot)$ is the regularized beta function, $I_z(a,b)=\frac{B_z(a,b)}{B(a,b)}$, where $B_z(a,b)=\int_0^z t^{a-1}(1-t)^{b-1}\,\mathrm{d}t$ is the incomplete beta function and $B(a,b)=B_1(a,b)$. Since $I_z(a,b)=1-I_{1-z}(b,a)$, \eqref{eq:pm} is also
\begin{equation}\label{eq:median}
p_m = I^{-1}_{\frac12}(m+1,\,n-m),
\end{equation}
the median of a $\Beta(m+1,n-m)$ distribution for $m<n$. For $m=0$ it is explicit:
\begin{equation}\label{eq:zero}
p_0 = 1-2^{-1/n}\approx \frac{\log 2}{n}.
\end{equation}

\begin{figure}[t]
\centering\includegraphics[width=\columnwidth]{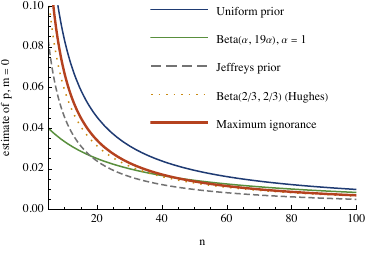}
\caption{Convergence of various approaches as the sample size increases, with zero realizations. Bayesian curves are posterior means.}\label{fig:conv}
\end{figure}

Comparing to alternative methods, the sample frequency corresponding to the ``empirical'' distribution, $p_s=\frac1n\sum_i^n x_i=\frac mn$, does not distinguish sample sizes when no event is observed: with $m=0$ it returns $0$ no matter the size of $n$. We note that one is constrained by the fact that matching the mean and variance of the Beta distribution constrains the shape of the prior. Then it becomes convenient that the Beta, being a conjugate prior, updates into the same distribution with new parameters. With a $\Beta(\alpha,\beta)$ prior, $n$ samples and $m$ realizations, the posterior is

\begin{equation}\label{eq:bayes}
p_b\sim\Beta(\alpha+m,\;\beta+n-m),
\end{equation}
with mean $\bar p_b=\frac{\alpha+m}{\alpha+\beta+n}$ (Figure~\ref{fig:conv}).

\section{Derivation}
Let $F_p(x)$ be the CDF of the binomial $\mathcal{B}(n,p)$. Having observed $m$, fix the partition $\{X\le m\}$ and $\{X>m\}$ of the sampling space. We are interested in $\{p:F_p(m)=q\}$ at the value of $q$ for which uncertainty about membership in this partition, under the sampling model, is maximal. The entropy is not that of the full count distribution or of a distribution over $p$. To get the maximum entropy probability, we need to maximize
\[
H_q=-\bigl(q\log q+(1-q)\log(1-q)\bigr).
\]
This is a very standard result: taking the first derivative w.r. to $q$, $\log(1-q)-\log q=0$, $0\le q\le1$, and since $H_q$ is concave in $q$, we get $q=\frac12$.

Now we must find $p$ by inverting the CDF. For $m<n$,
\[
F_p(m)=\sum_{k=0}^{m}\binom nk p^k(1-p)^{n-k}=I_{1-p}(n-m,\,m+1),
\]
which is continuous and strictly decreasing in $p$, from $1$ to $0$. Hence $F_p(m)=\frac12$ has the unique root \eqref{eq:pm}. In words: $p_m$ is the probability under which what we saw is a median outcome, so that the model assigns equal probability to seeing more than we did and to seeing no more than we did. For $m=n$, $F_p(n)=1$ for every $p$ and no entropy-maximizing root exists; we set $p_n=1$ as the upper-bound convention; we return to this boundary in Section~\ref{sec:hughes}.

We note another (though distinct) entropy approach in the literature. What is known as Jaynes' Brandeis problem \cite{jaynes63} maximises the entropy of the face probabilities of a die subject to a constraint on the mean, yielding a truncated geometric distribution that does not involve the number of tosses. Our approach instead places the entropy on the binary partition of the sampling distribution of the count; the sample size directly enters the estimator.

\subsubsection*{Laplace's Law of Succession} The problem of unknown probability goes back at least to Laplace's rule of succession, developed in connection with the classical problem of induction in his \textit{Essai philosophique sur les probabilit\'es} (1814) \cite{laplace1814}. Under an implicit \textit{uniform prior}, Laplace's estimate is $(m+1)/(n+2)$, which, in the absence of past realizations, is asymptotically $1/n$, compared to $\log(2)/n$ for the maximum ignorance probability. Both methods avoid the naive empirical estimate of zero. The difference with Laplace resides in that Laplace places ignorance on the unknown parameter, whereas we place it on a partition of the sampling distribution --a construction that requires no prior.

\section{Properties}\label{sec:prop}
\subsection{A guarantee without a prior}
The same inversion at a level other than $\half$ (following comments by Andrew Gelman) gives, for $0<q<1$,
\begin{equation}\label{eq:alpha}
U_q(m)=1-I^{-1}_q(n-m,m+1),\quad m<n,
\end{equation}
with $U_q(n)=1$. This is the root of $F_p(m)=q$ for $m<n$, and is decreasing in $q$. It is the one-sided Clopper--Pearson upper limit \cite{cp} at confidence level $1-q$; $p_m=U_{1/2}(m)$.

\begin{proposition}\label{prop:median}
For every integer $n\ge1$ and $q\in(0,1)$,
\begin{equation}\label{eq:coverage}
\inf_{0<p<1}\Prob_p\{U_q(X)\ge p\}=1-q,
\end{equation}
and coverage is strictly greater than $1-q$ at every interior $p$. Furthermore, $U_q$ is the pointwise smallest nondecreasing estimator (a deterministic function of the count) satisfying $\Prob_p\{\hat p(X)\ge p\}\ge1-q$ for all $p\in(0,1)$.
\end{proposition}
\begin{proof}
$F_p(m)$ increases in $m$ and decreases in $p$, so $U_q(m)$ increases in $m$. Fix $p$ and let $k$ be the number of counts with $U_q(m)<p$. If $k=0$, the noncoverage probability is zero. Otherwise $1\le k\le n$ and
\[
\Prob_p\{U_q(X)<p\}=F_p(k-1)<q,
\]
since $p>U_q(k-1)$. Taking $p\downarrow U_q(0)$ from above (but below $U_q(1)$) gives noncoverage tending to $q$, proving sharpness. For minimality, suppose a nondecreasing $\hat p$ has $\hat p(m_0)<U_q(m_0)$ for some $m_0$. Choose an interior $p$ strictly between these two values. Then $\{\hat p(X)<p\}\supseteq\{X\le m_0\}$, with probability $F_p(m_0)>q$ if $m_0<n$, and $1$ if $m_0=n$. This contradicts the coverage requirement.
\end{proof}

So whatever the true $p$, the maximum ignorance probability does not underestimate it more often than half the time (in fact its coverage is strictly greater than one half). No pointwise smaller nondecreasing estimator retains this guarantee. When $p$ is a probability of harm, it may be wise to err in such a manner. We note that we are only concerned with the probability of underestimation, not the effect or the higher moments associated with the error.
\subsection{Zero realizations and one-sided bounds}
With $m=0$, $U_q(0)=1-q^{1/n}\approx-\log q/n$; at $q=.05$ this is the ``rule of three'', $3/n$ \cite{hanley}. 

\section{The Bayesian Reading: Comments on Comments by Hughes}\label{sec:hughes}
Hughes \cite{hughes}, in a tour of binomial inference from the conjugate Bayesian side, made several remarks on \eqref{eq:pm}. They locate the estimator precisely, and we take them in turn.

\subsection{It is a formal Bayes estimator}
By \eqref{eq:median}, $p_m$ is the median of $\Beta(m+1,n-m)$, which is the posterior \eqref{eq:bayes} for $\alpha=1$, $\beta=0$. The ``$\Beta(1,0)$'' prior is the improper density
\[
\pi(p)\propto\frac{1}{1-p},
\]
obtained by dropping the normalizing constant before taking $\beta\downarrow0$ in $\Beta(1,\beta)$. The normalized priors instead converge weakly to a point mass at $p=1$. Accordingly, the method admits a generalized Bayesian representation.
The improper density itself is not a probability measure; it has no atom at $1$. Its posterior is proper iff $m<n$. If we update the proper $\Beta(1,\beta)$ priors then let $\beta\downarrow0$ , we get the same posterior for $m<n$. For $m=n$ the limiting proper posteriors concentrate at $1$, whereas the improper-prior posterior is not normalizable. Hughes calls the estimator incoherent from a Bayesian standpoint; the generalized representation qualifies this objection, but does not enter the entropy derivation.

\subsection{Closed form approximation}
Using the approximation $\mathrm{med}\,\Beta(a,b)\approx(a-\frac13)/(a+b-\frac23)$ for $a,b\ge1$ \cite{kermanmed}, Hughes obtains
\begin{equation}\label{eq:approx}
p_m\approx\frac{m+\frac23}{n+\frac13}.
\end{equation}
At $m=0$ the relative error of the approximation tends to $\frac{2}{3\log2}-1=-3.8\%$ for large $n$. The approximation is not used at $m=n$. Written as a shrinkage estimator, \eqref{eq:approx} is
\[
\frac{n}{n+\frac13}\cdot\frac mn+\frac{\frac13}{n+\frac13}\cdot 2 ,
\]
an algebraic weighted average of the sample frequency and $2$, which cannot be a prior mean on $[0,1]$. Equivalently it adds two thirds of a realization and removes one third of a non-realization. Compare with the usual members of the family $(m+a)/(n+a+b)$: uniform $(1,1)$, Jeffreys $(\frac12,\frac12)$, Agresti--Coull $(2,2)$ \cite{ac}, all of which pull toward $\frac12$.

\subsection{Asymmetry, and the relation to Clopper--Pearson}
The derivation used the event $\{X\le m\}$. The event $\{X\ge m\}$ has the same claim to maximum entropy and gives the root of $1-F_p(m-1)=\frac12$,
\[
\pminus=I^{-1}_{\frac12}(m,\,n-m+1),\qquad m\ge1,\quad p^-_0=0,
\]
the posterior median under $\Beta(0,1)$, i.e.\ $\pi(p)\propto1/p$. It is what \eqref{eq:pm} returns if one counts non-realizations and takes the complement, so $p_m$ is not invariant to relabeling. We have $\pminus<p_m$, with, by \eqref{eq:approx},
\[
p_m-\pminus\approx\frac{1}{n+\frac13},
\]
of smaller order than the sampling error $O(n^{-1/2})$ for fixed interior $p$; not necessarily so in the rare-event regime. By symmetry $\pminus$ is the pointwise largest nondecreasing estimator that is at most $p$ with probability at least one half, uniformly in $p$.

The two are the endpoints of something familiar. The Clopper--Pearson interval at confidence $1-\delta$ is
\[
\Bigl(I^{-1}_{\delta/2}(m,\,n-m+1),\;I^{-1}_{1-\delta/2}(m+1,\,n-m)\Bigr),
\]
with the usual endpoint conventions at $m=0,n$. Hughes identifies its ends with $\Beta(0,1)$ and $\Beta(1,0)$, which he reads as point masses at $0$ and $1$. As $\delta\uparrow1$ it does not close on a point: it closes on $[\pminus,p_m]$. The maximum ignorance probability is the upper limit of the two-sided Clopper--Pearson interval at zero confidence (equivalently, the one-sided upper limit at level $\frac12$ of Section~\ref{sec:prop}), and $[\pminus,p_m]$ is the residual interval of this particular construction. Its endpoints also occur in the literature on median-unbiased estimation (Carter et al. \cite{carter}). This approach concerns the directional choice of endpoint; it is not about another beta quantile construction.

For a probability of harm, we count adverse events and retain the upper endpoint. With $m=0$ the lower end is $p^-_0=0$, the empirical answer, which is what we set out to avoid; the upper end is \eqref{eq:zero}. A symmetric alternative (the mid-$p$ root of $\frac12[F_p(m)+F_p(m-1)]=\frac12$) also returns $0$ at $m=0$. So for a small count of harmful events, \eqref{eq:pm} is both informative and conservative, and we retain it. For an exact two-sided band it is reasonable to use Clopper--Pearson.

\begin{figure*}[t]
\centering\includegraphics[width=\textwidth]{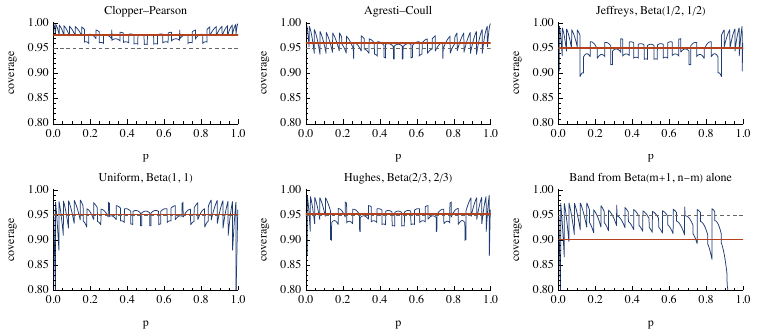}
\caption{Exact coverage of nominal 95\% intervals, $n=20$, as a function of $p$. Dashed: nominal level; solid horizontal: average coverage over $p$. Last panel: a band with both ends taken from $\Beta(m+1,n-m)$.}\label{fig:cov}
\end{figure*}

\subsection{The Beta\((2/3, 2/3)\) interval}

Hughes's suggestion is to retain the factor $2/3$ from  ~\eqref{eq:approx} and to embed it in a proper, symmetric prior: \(\mathrm{Beta}(2/3, 2/3)\). The corresponding Bayes estimator under squared-error loss is
\[
\frac{m + 2/3}{n + 4/3},
\]
and the equal-tailed credible interval is
\[
\bigl(I_{\delta/2}^{-1}(m + 2/3,\, n - m + 2/3),\;
I_{1-\delta/2}^{-1}(m + 2/3,\, n - m + 2/3)\bigr).
\]
Hughes reports that, among the approximate intervals he examines, this interval has the best small-sample coverage behaviour, staying close to the nominal level across the whole range of $p$ (Figure~\ref{fig:cov}).

We have two observations on the construction relative to the maximum-ignorance estimator. 

1) Equal-tailed intervals produced from a proper beta prior assign positive lower limits when $m=0$. Their coverage will tend to zero as $p \to 0$ (and, symmetrically, as $p \to 1$) \cite{bcd}. 

2) The two point estimators nearly coincide at $m = 0$, ($\log 2/n$ versus $(2/3)/(n + 4/3)$), but diverge at the other boundary. The maximum-ignorance rule produces $1$, while the $\mathrm{Beta}(2/3, 2/3)$ posterior mean produces $(n + 2/3)/(n + 4/3)$.

Consequently, for small samples, the interval of $\mathrm{Beta}(2/3, 2/3)$  provides a useful proper-prior two-sided approximation. The maximum-ignorance probability adapted to a different criterion.
\section{The Rare-Event Regime}\label{sec:rare}
The principal application of the maximum ignorance probability is not to the estimation of probabilities in the middle of the unit interval, but to the estimation of probabilities of events that have not occurred or have occurred very few times. The distinction is between the number of trials and the number of realizations. An empirical frequency below 1\% may be based on one realization or on thousands; the two situations are statistically quite different.

\subsection{Absence of past realizations}
With zero realizations in $n$ trials, \eqref{eq:zero} gives a positive probability that decreases with exposure, assuming we still have no event. It is the probability under which the absence of the event has probability exactly one half. The upper bound $U_{.05}(0)$ instead assigns a probability of $.05$ to that absence. More generally, for a target risk $r$,
\[
U_q(0)\le r\quad\Longleftrightarrow\quad
n\ge\frac{\log q}{\log(1-r)}.
\]
Thus, with zero realizations, $69$ trials suffice for the maximum ignorance point estimate to fall below 1\%, but $299$ trials are required for the one-sided 95\% confidence bound to fall below 1\%.

\subsection{A few realizations and the Poisson limit}
For fixed $m$ and $n\to\infty$, set $p=\lambda/n$. The binomial CDF converges to the Poisson CDF. Owing to the monotonicity and continuity of the limiting CDF in $\lambda$,
\begin{equation}\label{eq:poisson}
n p_m\longrightarrow \lambda_m,\qquad
 e^{-\lambda_m}\sum_{j=0}^{m}\frac{\lambda_m^j}{j!}=\frac12,
\end{equation}
where $\lambda_m$ is the median of a gamma distribution with shape $m+1$ and unit rate. For $m=0$, $\lambda_0=\log 2$; for $m=1,2$, the values are $1.67835$ and $2.67406$, respectively.

The empirical estimator in this regime is $m/n$. For $m>0$, its relative difference from the maximum ignorance probability, measured against the empirical frequency, satisfies
\begin{equation}\label{eq:relative}
\frac{p_m-m/n}{m/n}\longrightarrow
\frac{\lambda_m-m}{m}\approx\frac{2}{3m},
\end{equation}
where the last approximation follows from Hughes's beta median approximation \eqref{eq:approx} in the fixed-count limit. The difference in absolute probability vanishes as $n$ increases, but the relative difference need not. One realization gives an upward adjustment of approximately 68\%, two realizations 34\%, and five realizations 13\%. 
\begin{table}[!t]
\centering\footnotesize
\caption{Rare events: exact binomial estimates for $n=1{,}000$ trials. All probabilities are in percent.}\label{tab:rare}
\begin{tabular}{@{}rccc@{}}
\toprule
$m$ & Empirical & Maximum ignorance & 95\% upper bound\\
\midrule
0 & 0 & .0693 & .2991\\
1 & .1000 & .1678 & .4735\\
2 & .2000 & .2673 & .6282\\
5 & .5000 & .5668 & 1.0484\\
9 & .9000 & .9665 & 1.5653\\
\bottomrule
\end{tabular}
\end{table}

Table~\ref{tab:rare} illustrates the distinction. Even with a thousand trials, the relative adjustment for one or two realizations is considerable. Moreover, five realizations in a thousand trials are insufficient to establish that the risk is below 1\% at the one-sided 95\% confidence level.

\subsection{The nonvanishing relative influence of the prior}
The usual argument that the influence of the prior disappears with sample size requires qualification. For a fixed interior probability, the number of realizations grows with the number of trials. For rare events, however, the relevant limiting experiment is $p=\lambda/n$, with $\lambda$ finite, so that the count remains of order one. A large sample need not constitute a large amount of information about the probability in relative terms. Indeed, the relative standard deviation of the empirical frequency is $\sqrt{(1-p)/(np)}$, which does not tend to zero in this experiment.

For fixed observed $m$ and fixed $\alpha,\beta>0$, the conjugate posterior mean satisfies
\begin{equation}\label{eq:priorlimit}
 n\bar p_b=\frac{n(m+\alpha)}{n+\alpha+\beta}\longrightarrow m+\alpha.
\end{equation}
Combining this with \eqref{eq:poisson} gives
\begin{equation}\label{eq:priorratio}
\frac{\bar p_b}{p_m}\longrightarrow
\frac{m+\alpha}{\lambda_m}.
\end{equation}
In particular, with no realizations,
\begin{equation}\label{eq:zeroratio}
\boxed{\lim_{n\to\infty}\frac{\bar p_b}{p_0}=\frac{\alpha}{\log 2}.}
\end{equation}
The discrepancy vanishes in absolute probability, but not in relative probability. For two fixed beta priors with parameters $\alpha_1,\alpha_2>0$, the ratio of their posterior means tends to $(m+\alpha_1)/(m+\alpha_2)$. For $m=0$ this becomes $\alpha_1/\alpha_2$, regardless of sample size.

\begin{table}[!t]
\centering\footnotesize
\caption{Limiting ratio of posterior mean to maximum ignorance probability, with fixed count $m$ and $n\to\infty$.}\label{tab:priorratio}
\begin{tabular}{@{}lrrr@{}}
\toprule
Prior & $m=0$ & $m=1$ & $m=5$\\
\midrule
Kerman \cite{kerman}, $\alpha=1/3$ & .481 & .794 & .941\\
Jeffreys, $\alpha=1/2$ & .721 & .894 & .970\\
Hughes, $\alpha=2/3$ & .962 & .993 & .999\\
Uniform, $\alpha=1$ & 1.443 & 1.192 & 1.058\\
Agresti--Coull, $\alpha=2$ & 2.885 & 1.787 & 1.235\\
\bottomrule
\end{tabular}
\end{table}

This is not merely an artifact of using the posterior mean. With a fixed proper beta prior, the posterior law of $np$ converges to a gamma law of shape $m+\alpha$ and unit rate. Its quantiles, including its median, retain dependence on $\alpha$.  The maximum ignorance construction, on the other hand, requires no prior since it is completely determined by the requirement that the observed count be a median outcome under the Poisson law~\eqref{eq:poisson}.

\subsection{Where the advantage lies}

\begin{figure}[htbp]
    \centering
    \includegraphics[width=\columnwidth]{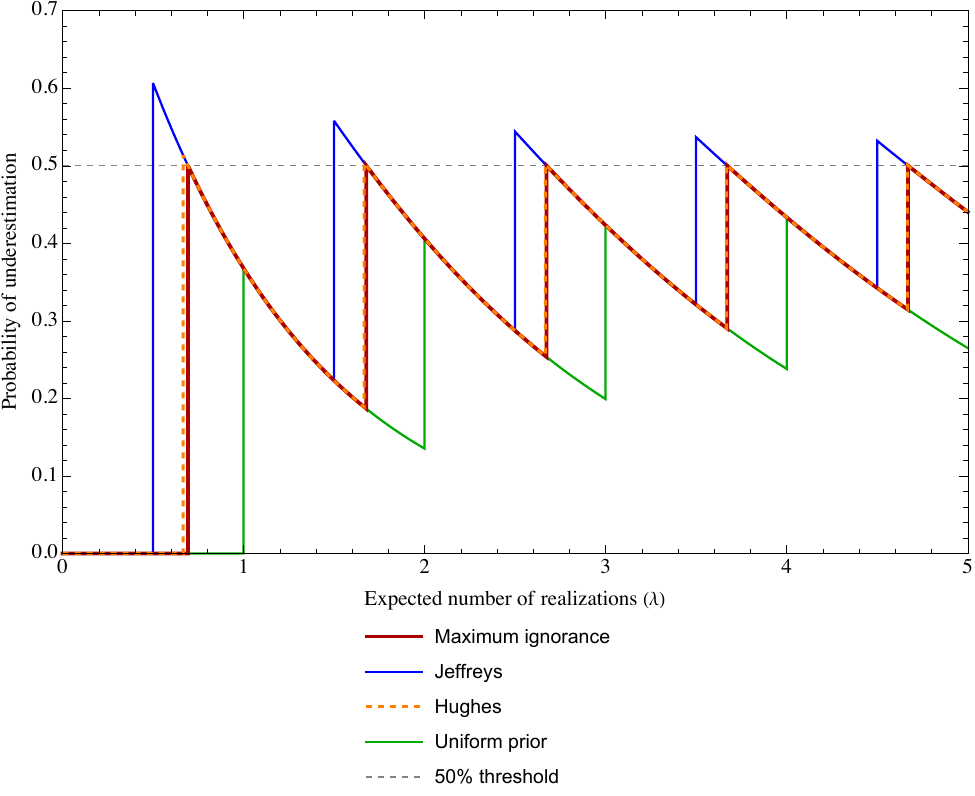}
    \caption{Probability of underestimating the true probability
    in the Poisson limiting regime, as a function of the expected
    number of realizations $\lambda=np$. The maximum ignorance
    probability is calibrated to approach, but never exceed,
    the $1/2$ threshold. Both the Jeffreys and Hughes posterior
    means violate this threshold, while the uniform-prior
    posterior mean is more conservative than necessary.}
    \label{fig:underestimation}
\end{figure}

In the situations where the probabilities are small and the count $m$ is low, the prior can produce a material difference. Consider $n=100$ and $p=.006$. The probability of zero realizations is $(.994)^{100}\approx .548$. On that outcome the Jeffreys posterior mean is $.5/101\approx .00495$, below the true probability, while the maximum ignorance probability is $1-2^{-1/100}\approx .00691$. Thus the Jeffreys posterior mean underestimates $p$ more than half the time in this example. The uniform-prior posterior mean is higher than the maximum ignorance probability at zero realizations, but the latter has the exact uniform coverage and minimality property of Proposition~\ref{prop:median}. 

Our approach is particularly applicable for events for which there is no defensible external prior and for which underestimation matters. 

Figure~\ref{fig:underestimation} illustrates the advantage of
the maximum ignorance probability over the Bayesian posterior
means in the rare-event regime. The probability of
underestimation is bounded by $1/2$ uniformly in $\lambda$,
without the need to specify a prior. Note that even the Hughes
estimator, numerically very close to ours, violates this
condition for some values of $\lambda$. The uniform-prior
posterior mean, on the other hand, achieves the bound at the
expense of unnecessary conservatism. The maximum ignorance
probability is the least conservative nondecreasing estimator
consistent with the directional guarantee of Proposition~1.

\section{Application}
What can we say about a specific doctor or center's adverse-outcome rate based on $n$ observations?

\emph{Illustration:} Consider a thoracic surgeon who performs cardiac and lung transplants, emergency bypasses, and operations for aortic ruptures. Assume a comparable population has a 5\% perioperative mortality rate and that the surgeon performs $n=60$ operations without a single reported death.

What can we reasonably say, statistically, about the probability of perioperative death? Mortality and surgical error are not synonymous.

The probability we estimate is conditional on being selected to be operated on by that specific doctor in that specific unit. Selection and differences in case mix preclude a direct comparison with other units unless the populations are comparable.

Assuming independent operations with a common probability of the specified adverse outcome, we are concerned with $Y\in\{0,1,\ldots,n\}$, a binomially distributed r.v.\ $\sim\mathcal{B}(n,p)$, where $n$ is the number of trials and $p$ is the probability of failure per trial. Clearly, we have no idea what $p$ is and need to produce our best estimate conditional on, here, $y=0$.

Applying \eqref{eq:zero} with $n=60$, we have $p_0=1-2^{-1/60}=0.01149$. The one-sided bounds \eqref{eq:alpha} are $U_{.25}(0)=0.0228$ and $U_{.05}(0)=0.0487$. Sixty operations without a death only just exclude a risk of 5\% at the one-sided 95\% confidence level, since $.95^{60}=.046$. 

\begin{figure}[t]
\centering\includegraphics[width=\columnwidth]{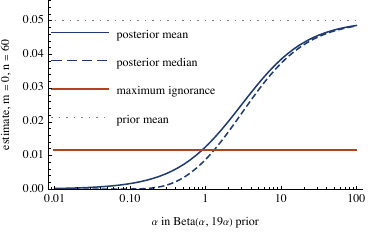}
\caption{The surgeon, $m=0$, $n=60$. Bayesian estimate under a $\Beta(\alpha,19\alpha)$ prior, all with prior mean $.05$, as a function of $\alpha$.}\label{fig:prior}
\end{figure}

Why is this preferable to a Bayesian approach when, say, $n$ is moderately large? A Bayesian would start with a prior expectation of, say, $.05$, and update based on information. But the mean alone leaves the concentration of the prior unspecified. Since the mean is $\frac{\alpha}{\alpha+\beta}$, we can eliminate one parameter. Let us say we start with $\Beta(\alpha,19\alpha)$ and have no idea of the variance. The posterior mean is $\alpha/(20\alpha+60)$, which runs over the whole of $(0,.05)$ as $\alpha$ runs over $(0,\infty)$: $.0016$ for $\alpha=.1$, $.0125$ for $\alpha=1$, $.038$ for $\alpha=10$ (Figure~\ref{fig:prior}). It becomes all in the parametrization. The ``noninformative'' choices do not agree either (Table~\ref{tab:surgeon}).

\begin{table}[!t]
\centering\footnotesize
\caption{Point estimates of $p$ for $m=0$, $n=60$.}\label{tab:surgeon}
\begin{tabular}{@{}llc@{}}
\toprule
Method & Formula & Estimate\\
\midrule
Empirical & $m/n$ & $0$\\
Jeffreys, mean & $(m+\frac12)/(n+1)$ & $.0082$\\
Hughes $\Beta(\frac23,\frac23)$, mean & $(m+\frac23)/(n+\frac43)$ & $.0109$\\
Approximation \eqref{eq:approx} & $(m+\frac23)/(n+\frac13)$ & $.0110$\\
\textbf{Maximum ignorance} & $1-2^{-1/n}$ & $\mathbf{.0115}$\\
$\Beta(1,19)$, mean & $(m+1)/(n+20)$ & $.0125$\\
Uniform, mean & $(m+1)/(n+2)$ & $.0161$\\
Agresti--Coull & $(m+2)/(n+4)$ & $.0313$\\
\bottomrule
\end{tabular}
\end{table}

\section{Convexity}
For zero realizations the map \(n\mapsto 1-2^{-1/n}\) is strictly convex on \(n\ge 1\). Consequently, for a random sample size \(N\ge 1\) with finite mean,
\[
\mathbb{E}\bigl[1-2^{-1/N}\bigr]\ge 1-2^{-1/\mathbb{E}[N]}.
\]
So replacing a variable number of trials by an expectation understates the average of the zero-realizations.
\section{Conclusion}

The chief value of the maximum ignorance probability is in the estimation of rare-event probabilities when there are no past realizations or only a few. The number of trials alone is a poor indication of the precision of a rare-event frequency: the relative adjustment to the empirical estimate can remain substantial even in very large samples. More importantly, the relative influence of a fixed Bayesian prior persists in the fixed-count regime, even as exposure tends to infinity.

The advantage of the method is thus greatest when realizations are scarce and there is no reliable basis for the specification of a prior. Furthermore, the maximum ignorance probability is the smallest nondecreasing estimator that does not underestimate the true probability more than half the time, uniformly over the parameter space. Hughes's symmetric Bayesian extension offers a useful approximate two-sided interval in small samples, whereas the one-sided construction is particularly suited to the estimation of rare adverse events.

The present solution is particularly applicable to the classical problem of induction, as exemplified by the Black Swan problem --under the limitations of the standard assumption of Bernoulli draws. How much can we infer about the probability of an event from its non-occurrence in the past? The empirical frequency provides the same answer—zero—regardless of the number of observations, while the Bayesian answer requires additional assumptions about the probability we are trying to estimate. The maximum ignorance probability allows us to extract information from the absence of realizations without introducing such assumptions about the parameter.

\end{document}